\documentclass[11pt]{article}

\usepackage[T1]{fontenc}
\ifdefined\NEXAISSubmissionMode
  \usepackage[submission]{nexais}
\else
  \usepackage[preprint]{nexais}
\fi
\usepackage{amsmath,amssymb,amsthm,bm,mathrsfs,mathtools}
\usepackage{graphicx,booktabs,array,xcolor}
\graphicspath{{figures/}}
\usepackage[normalem]{ulem}
\definecolor{messageaccent}{cmyk}{0,0.85,0.85,0.5}

\DeclareRobustCommand{\rev}[1]{#1}
\usepackage{tgpagella,tgheros}
\usepackage[a4paper,margin=26mm]{geometry}
\usepackage[protrusion=true,expansion=false]{microtype}

\usepackage[round,authoryear]{natbib}
\setcitestyle{authoryear,round,citesep={;},aysep={,},yysep={;}}
\usepackage[flushleft]{threeparttable}
\usepackage[font=small,labelfont=bf]{caption}
\usepackage[shortlabels]{enumitem}
\usepackage{flafter} 

\usepackage[breaklinks=true]{hyperref}
\nexaishypersetup
\usepackage[capitalize,nameinlink,noabbrev]{cleveref}

\setlist{nosep,leftmargin=1.6em}
\providecommand{\RR}{\mathbb{R}}
\providecommand{\cN}{\mathcal{N}}
\providecommand{\cO}{\mathcal{O}}

\providecommand{\one}{\bm{1}}
\providecommand{\norm}[1]{\|#1\|}
\providecommand{\argmin}{\mathop{\mathrm{argmin}}}
\providecommand{\diag}{\mathrm{diag}}
\providecommand{\var}{\operatorname{var}}
\let\hat\widehat
\let\tilde\widetilde
\numberwithin{equation}{section}
\ifdefined\example\else
  \theoremstyle{definition}
  \newtheorem{example}{Example}[section]
\fi

\providecommand{\Rom}[1]{\text{\uppercase\expandafter{\romannumeral #1\relax}}}

\begin{document}

\title{\rev{Classical} multidimensional scaling with noisy data}
\author[1]{Yicheng Zeng\thanks{E-mail: \texttt{zengyicheng@mail.sysu.edu.cn}.}}
\author[2]{Archer Gong Zhang\thanks{E-mail: \texttt{archer.zhang@glasgow.ac.uk}. The first two authors make equal contributions.}}
\author[3]{Hengchao Chen\thanks{E-mail: \texttt{hengchao.chen@mail.utoronto.ca}.}}
\author[3,4]{Qiang Sun\thanks{Corresponding author. E-mail: \texttt{qsunstats@gmail.com}.}}
\affiliation[1]{Sun Yat-sen University}
\affiliation[2]{University of Glasgow}
\affiliation[3]{University of Toronto}
\affiliation[4]{MBZUAI}

\paperabstract{%
Multidimensional scaling (MDS) is a technique that embeds data points into a lower-dimensional space while preserving pairwise distance patterns. This approach renders high-dimensional data relationships visually accessible, facilitating easier understanding and interpretation. This paper provides an overview of MDS methods for noisy data.  First, we review the general formulation of \rev{classical MDS (CMDS) from an optimization perspective, together with several major extensions and statistical frameworks for handling noisy or contaminated dissimilarities}. 
We then examine how noise levels and dimensionality affect CMDS embeddings under signal-plus-noise models 
\rev{and how this degradation propagates to downstream clustering. 
We further review high-dimensional debiasing methods for mitigating these effects.} 
Finally, we discuss several potential research directions.
}

\date{\today}


\maketitle

\tableofcontents

\section{Introduction}\label{sec:1}

\rev{The development of the classical multidimensional scaling (CMDS) dates back to the 1930s and 1940s, arising from both mathematical and psychometric interests. In mathematics, \cite{schoenberg1935remarks} investigated the problem of embedding points into Euclidean space given their pairwise distance matrix, a contribution that initially received little attention in psychometrics. Around the same time, \cite{young1938discussion} independently presented an almost identical finding in {\it Psychometrika}, motivated by psychophysical research on the dimensionality of stimulus sets. They formalized the notion of Euclidean distance matrices (EDM), defining conditions under which a distance matrix could be represented in Euclidean space.
}

\rev{
Building on these foundations, CMDS emerged as a psychological research tool in the mid-20th century. Originally designed to visualize similarities or dissimilarities among objects, such as stimuli or preferences, in a low-dimensional space \citep{eckart1936approximation, torgerson1952multidimensional,gower1966some,shepard1962analysis,kruskal1964multidimensional}, the method has since been extended far beyond psychology. 
}
The technique has been applied to visualize correlations in gene expression profiles \citep{brazma2000gene}, connection information in wireless networks \citep{shang2003localization}, similarities in consumer purchasing behaviors \citep{woodside1974effect}, and patterns of linguistic usage across different regions \citep{biber1995dimensions}.  This approach renders complex relationships visually accessible, facilitating easier understanding and interpretation.

CMDS was originally motivated by the need to represent objects in a low-dimensional Euclidean space based on their pairwise dissimilarities, even when the data are noisy or the dissimilarities are not strictly Euclidean. Classical results, such as \cite{gower1982euclidean,gower1985properties}, guarantee the construction of a point configuration only when the input matrix is an exact Euclidean distance matrix. However, in practice, data rarely satisfy this condition. Measurement errors may corrupt observed distances, as in attempts to infer three-dimensional molecular structures from NMR spectroscopy. In other cases, the natural dissimilarities may be inherently non-Euclidean, such as the great circle distances between points on a sphere. In many applications, there is no expectation that the objects truly reside in Euclidean space; rather, the goal is to approximate their pairwise proximities with a Euclidean representation for visualization, exploration, and subsequent tasks such as clustering.

A significant advance came with Warren Torgerson in his doctoral dissertation \citep{torgerson1951theoretical} under Harold Gulliksen. Torgerson extended the approach proposed in \cite{young1938discussion} to develop a practical method for MDS, addressing the additive-constant problem arising from the undetermined zero point of comparative distances\footnote{As stated in the abstract of \citet{torgerson1952multidimensional}, ``a comparative distance is not a distance in the usual sense of the term, but is a distance minus an
unknown constant.''}. His work laid the foundation for what is now known as CMDS, explicitly designed to embed noisy or imperfect data while preserving as much of the Euclidean structure as possible. 

Later, \cite{shepard1962analysis} introduced the nonmetric MDS problem, later formalized as an optimization task by \cite{kruskal1964multidimensional}, who subsequently proposed an alternating minimization algorithm to solve it \citep{kruskal1964nonmetric}. These developments gave rise to flexible methodologies capable of handling non-Euclidean structures and qualitative dissimilarities. Over time, further extensions emerged, including weighted MDS to accommodate data of varying reliability and robust MDS to mitigate the influence of outliers.  
Through these advances, MDS evolved from a theoretical construct into a practical and versatile tool, widely applied in psychometrics, the social sciences, biology, and, more recently, machine learning, consistently aiming at uncovering low-dimensional representations from complex dissimilarity data.

\begin{figure}[h]
    \centering
    \begin{minipage}{0.49\linewidth}
    \centering
    \includegraphics[width=0.95\linewidth]{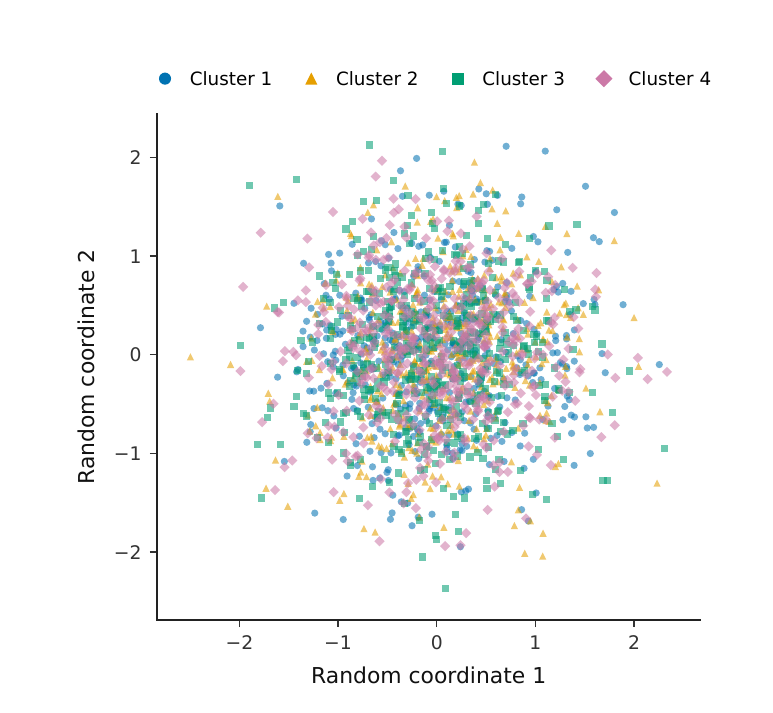}
    \label{fig1a}
    \end{minipage}
        \begin{minipage}{0.49\linewidth}
    \centering
    \includegraphics[width=0.95\linewidth]{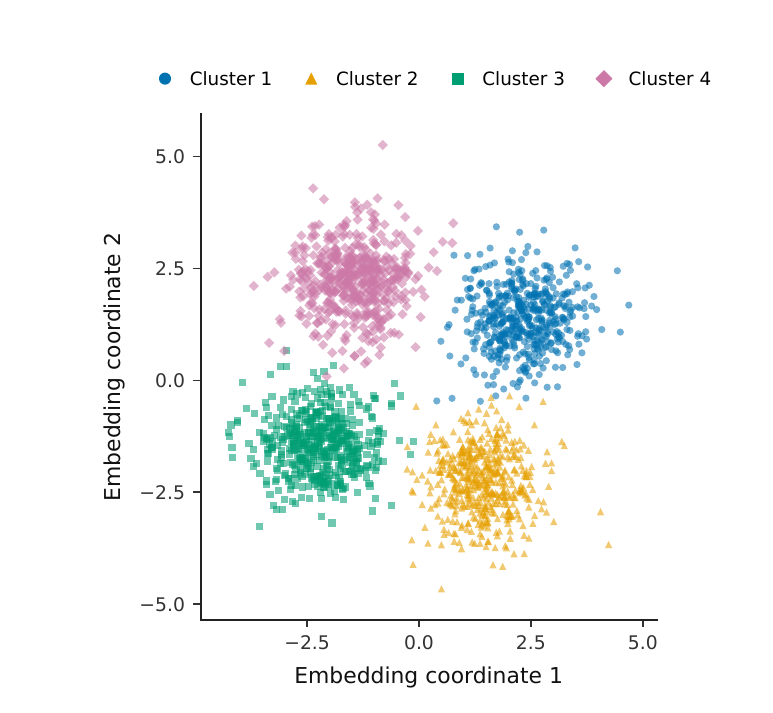}
    \label{fig1b}
    \end{minipage}
    \caption{\rev{Generate samples from four Gaussian distributions $\cN (\mu_i, \sigma^2 I_d)$ with means $\mu_i\in \RR^d$, $1\le i\le 4$. The first two coordinates of $\mu_i$ are set to $(2,2)$, $(-2,2)$, $(-2,-2)$ and $(2,-2)$, respectively, while all remaining coordinates are zero. The left panel shows two randomly selected data coordinates among the total $1000$ coordinates, and the right panel shows the two-dimensional CMDS embedding. Colors indicate the true cluster labels.}}
    \label{fig1}
\end{figure}

\begin{figure}[h]
   \centering
   \includegraphics[width=0.75\textwidth]{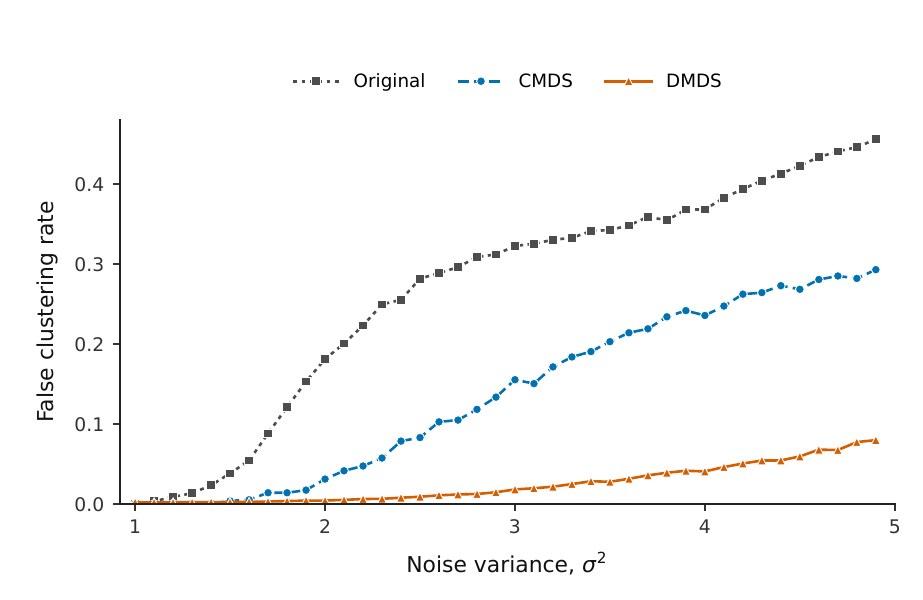} 
   \caption{\rev{
   Generate three Gaussian clusters $\cN (u_i,\sigma^2 I_d)$ with means $u_1$, $u_2$, $-u_1-u_2$, where the coordinates of $u_1$ and $u_2$ are uniformly drawn from $[-0.4,0.4]$ and $[0.5,0.9]$, respectively. Each cluster contains $n=20$ samples (total sample size $3n=60$) in dimension $d=180$. The noise level $\sigma^2$ varies from $1$ to $5$ with an increment of $0.1$. 
   Clustering is performed using the average linkage algorithm on the pairwise distance matrix computed from the original data and on the matrices constructed from the CMDS and DMDS embeddings, respectively.
   Here, DMDS refers to a debiased version of CMDS in which the top $r$ eigenvalues are corrected, following \cite{peterfreund2021multidimensional}, where it is referred to as MDS+. The parameter $r$ denotes the embedding dimension. Each experiment is repeated $1000$ times, and the false clustering rate is computed as the average over these repetitions. 
   }}
   \label{fig2}
\end{figure}

\rev{
To illustrate the geometric structure captured by CMDS and to examine its clustering performance under varying noise levels, we present two simulation examples. Figure \ref{fig1} visualizes a simple case where samples are generated from four Gaussian distributions with well-separated means. The left panel displays two randomly selected coordinates among all $1000$ data dimensions, while the right panel shows the two-dimensional CMDS embedding, which clearly recovers the underlying cluster geometry. 
Figure \ref{fig2} reports a more systematic comparison of clustering performance between CMDS and a debiased variant of it (DMDS).  
In this example, three Gaussian clusters are generated under different noise levels, and the average false clustering rate is computed over $1000$ repetitions using the average linkage algorithm. 
The results demonstrate that DMDS provides more stable and accurate clustering as the noise level increases.
}

Despite a rich body of literature, including textbooks \citep{borg2005modern, borg2012applied, cox2000multidimensional} and reviews \citep{mead1992review, mugavin2008multidimensional, jaworska2009review, hout2013multidimensional, ding2018fundamentals, saeed2018survey, saeed2019state}, there remains no comprehensive review dedicated specifically to the application and challenges of MDS in the presence of noise.  
\rev{In this work, we aim to fill this gap by considering the effect of two types of noise on MDS: additive random noise and outliers.}
For \rev{additive random noise}, we will review methods and theories related to CMDS under two signal-plus-noise models: one that directly models the observed proximities and another that models the hidden stimuli. These theories will illustrate how random noise can impact the original CMDS. Regarding outliers, we will examine three robust methods resistant to outliers: iterative step modification, objective function modification, and outlier filtering. 

\paragraph{Overview.} 
\rev{
This article is structured as follows. Section~\ref{sec:2} first introduces CMDS and distinguishes its strain criterion from direct distance-fitting criteria such as raw STRESS and SSTRESS. 
It then reviews related MDS formulations, organized by their treatment of
proximity transformations, pairwise weights, measurement errors and
outliers, and target geometry. Section~\ref{sec:CMDS_noise} reviews the statistical behavior of CMDS under
noisy dissimilarities, including the effects of noise on embedding accuracy
and downstream clustering, as well as recent methods for bias correction designed to mitigate these effects. Finally, Section~\ref{sec:conclusion} summarizes the main conclusions and discusses directions for future research.
}

\section{Classical Multidimensional Scaling and Extensions}\label{sec:2}

\subsection{Classical Multidimensional Scaling}

This subsection describes CMDS, the foundational spectral MDS method. 
\rev{
We first consider the exact Euclidean setting, in which $p_{ij}=\|x_i-x_j\|_2$ for a configuration
$X=(x_1,\ldots,x_n)^\top\in\mathbb R^{n\times d}$.}  
The original idea of CMDS is to recover a low-dimensional data configuration $Y=(y_1,\cdots,y_n)^\top\in \RR^{n\times r}$ based on the pairwise distance matrix $D(X) \coloneqq (d_{ij}(X)) = (d(x_i,x_j))\in \RR^{n\times n}$. 
As a result, CMDS serves as a dimensionality reduction technique, facilitating downstream tasks like clustering on the reduced embeddings \citep{little2023analysis,chen2025multidimensional,shen2024statistical,aflalo2013spectral}.  

\paragraph{The CMDS strain criterion.}  
From a Gram matrix perspective, CMDS first transforms the elementwise squared distance matrix $D^{2}(X):= (d^2_{ij}(X))$ into a centered Gram matrix through double-centering:
\#\label{double_centering}
B=-\frac{1}{2}JD^{2}(X) J
=(X-\one_n \bar\mu_n^\top)(X-\one_n \bar\mu_n^\top)^\top
=(JX)(JX)^\top 
=\bar X \bar X^\top,
\#
where $\bar\mu_n=\sum_{i=1}^n x_i/n$ is the empirical mean of the data, and $J=I_n-n^{-1}\one_n\one_n^\top$ is the centering matrix. Here, $I_n$ denotes the $n\times n$ identity matrix and $\one_n$ is the vector of $n$ ones. 
CMDS then minimizes the strain criterion
\#\label{equ:CMDS-loss}
\tilde X_r \in \argmin_{Y\in\RR^{n\times r}}\norm{YY^\top-B}^2_{\rm F}.
\#
Thus, CMDS approximates $B$ by a positive semidefinite Gram matrix of rank at most $r$ that minimizes the Frobenius error \citep{mardia1978some}. Let 
\$
B=\widehat V\widehat\Lambda\widehat V^\top
\$
be an eigen-decomposition of $B$, and let 
$\widehat\Lambda_r=\operatorname{diag}
(\widehat\lambda_1,\ldots,\widehat\lambda_r)$ contain its $r$ largest eigenvalues, with corresponding eigenvectors
$\widehat V_r=(\widehat v_1,\ldots,\widehat v_r)$. A rank-$r$ CMDS embedding is then given by
\$
\widetilde X_r=\widehat V_r\widehat\Lambda_r^{1/2}.
\$

\paragraph{Direct distance-fitting criteria.}  
Another natural criterion directly fits the elementwise squared dissimilarities:
\#\label{eq:opt_mds}
\min_{Y\in\mathbb{R}^{n\times r}}
\left\|D^2(X)-D^2(Y)\right\|_{\mathrm F}^2.
\#
This criterion is known as SSTRESS
\citep{takane1977nonmetric}. Although closely related to strain, SSTRESS is not
generally equivalent to \eqref{equ:CMDS-loss}. Indeed, for a centered
configuration $Y$, let $E=B-YY^\top$. Then
\#\label{eq:strain-sstress-relation}
\left\|D^{2}(X)-D^{2}(Y)\right\|_{\mathrm F}^2
=
4\|E\|_{\mathrm F}^2
+2n\|\operatorname{diag}(E)\|_2^2
+2\{\operatorname{tr}(E)\}^2.
\#
Hence, SSTRESS additionally penalizes the diagonal and trace components of the Gram-matrix approximation error. The two criteria share a zero-loss solution when $B\succeq0$ and $\operatorname{rank}(B)\le r$, but their minimizers generally differ outside this exact-representation regime. Another widely used criterion is raw STRESS \citep{kruskal1964multidimensional}, which fits distances on
their original scale: 
\#\label{STRESS}
\min_{Y\in\mathbb{R}^{n\times r}}
\left\|D(X)-D(Y)\right\|_{\mathrm F}^2.
\#

\paragraph{Sensitivity to perturbations.} 
The three criteria respond differently to perturbations of the observed dissimilarities. Suppose that $D$ is perturbed to $D+H$,  where $H$ is symmetric with zero diagonal and $D+H$ remains entrywise nonnegative. Raw STRESS fits distances on their original scale, so its target changes by $H$. By contrast, the squared-distance target used by SSTRESS changes according to 
\$
(D+H)^{ 2}-D^{ 2}
= 2D\circ H+H^{ 2},
\$
where $\circ$ denotes the Hadamard product and all matrix squares in this comparison are taken elementwise. Thus, for a small error $h_{ij}$ in
the pair $(i,j)$, the leading perturbation of the corresponding squared dissimilarity is $2d_{ij}h_{ij}$. An error of a fixed absolute size therefore has greater direct leverage in SSTRESS when it occurs at a large dissimilarity.

CMDS acts on the double-centered squared dissimilarities. Writing
\$
B(D):=-\frac12 JD^{2}J,
\$
the corresponding perturbation is
\$
B(D+H)-B(D)
=
-J(D\circ H)J-\frac12 JH^{2}J.
\$
Consequently, errors attached to large dissimilarities can also strongly affect the strain criterion, while double-centering distributes the effect of a localized error across the Gram matrix.

Raw STRESS does not contain the multiplicative factor $D$ and is therefore less directly amplified by the magnitude of the underlying dissimilarity. Nevertheless, a grossly inconsistent large dissimilarity can still distort the
fitted configuration through the geometric coupling among pairwise distances. Weighting schemes can modify this tradeoff. For example, Sammon's inverse-dissimilarity weights emphasize the preservation of small distances, potentially at the expense of large-scale structure
\citep{sammon1969nonlinear}.

These algebraic comparisons do not imply a universal robustness ordering, because the perturbation of the fitted configuration also depends on the weights, the perturbation pattern, and the geometry of the data. Perturbational analyses of classical scaling and the strain criterion are provided by \citet{sibson1979studies} and \citet{lewis2006sensitivity}. Such local sensitivity results should be distinguished from resistance to gross outliers.

Although the preceding construction starts from Euclidean distances, CMDS is also commonly applied to a general symmetric dissimilarity matrix $D$. In this case, the double-centered matrix $B=-\frac12 JD^{2}J$ may be indefinite, and strain and SSTRESS can yield substantially different embeddings. The following example illustrates this distinction.

\begin{figure}[h]
    \centering
    \includegraphics[width=\textwidth]
    {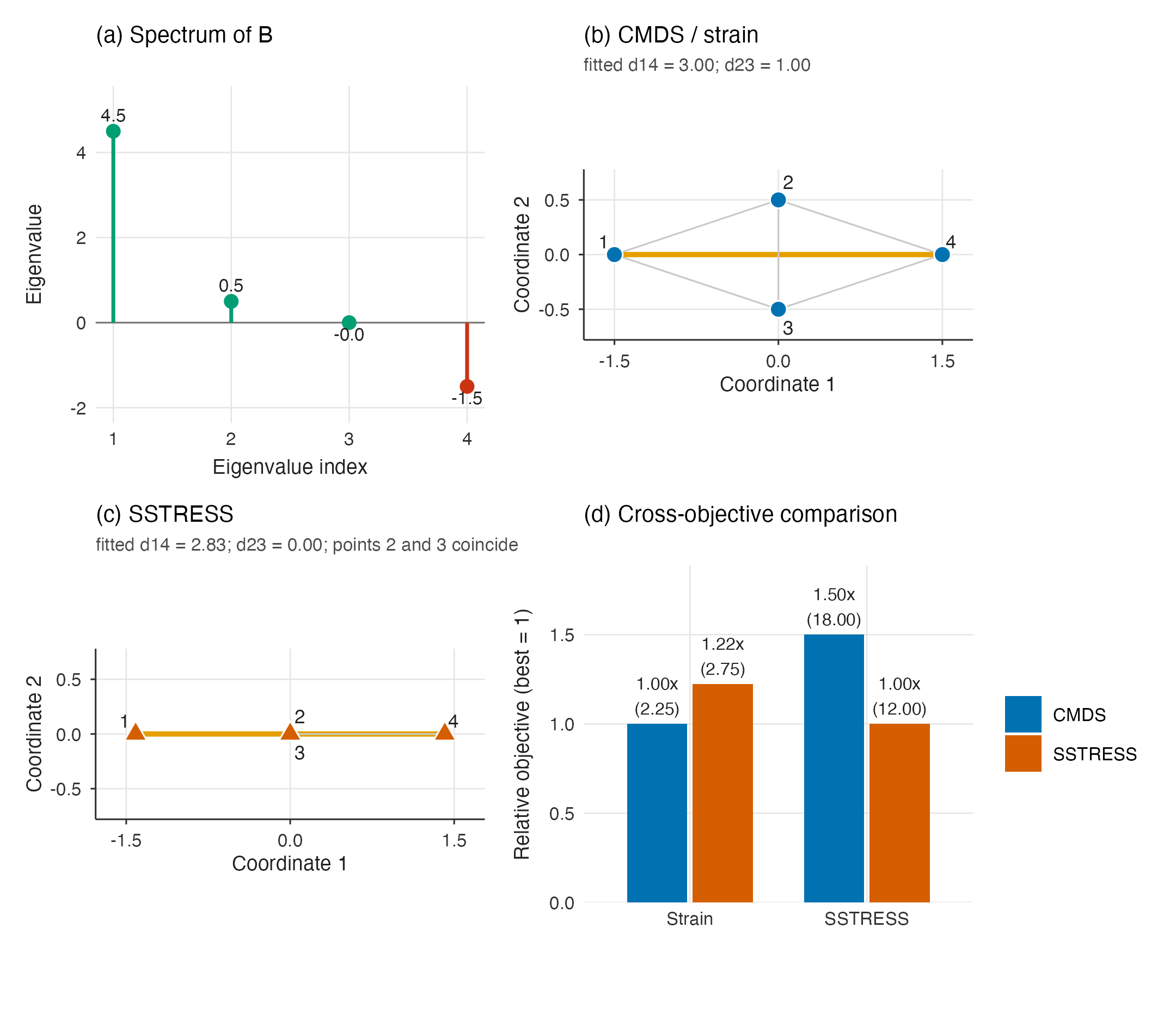}
    \caption{CMDS and SSTRESS embeddings for the non-Euclidean dissimilarity
    matrix in \eqref{eq:cmds-sstress-example}. Panel (a) shows the spectrum of
    the double-centered matrix $B$; panels (b) and (c) show the CMDS and
    SSTRESS embeddings on a common coordinate scale; and panel (d) evaluates
    both embeddings under the two objective functions. The highlighted edges in (b) and (c) correspond to the input dissimilarity $d_{14}=3$.}
    \label{fig:cmds-sstress-example}
\end{figure}

\begin{example}[Different CMDS and SSTRESS embeddings]\label{ex:cmds-sstress}
Consider the dissimilarity matrix
\#\label{eq:cmds-sstress-example}
D=
\begin{pmatrix}
0&1&1&3\\
1&0&1&1\\
1&1&0&1\\
3&1&1&0
\end{pmatrix},
\qquad
B=-\frac12 JD^{2}J.
\#
The eigenvalues of $B$ are $9/2$, $1/2$, $0$, and $-3/2$. 
Hence, $B$ is indefinite, implying that the dissimilarities in $D$ cannot be exactly represented by points in a Euclidean space. For $r=2$, centered representatives of the CMDS and SSTRESS minimizers, respectively, are
\$
Y_{\mathrm C}=
\begin{pmatrix}
-3/2&0\\
0&1/2\\
0&-1/2\\
3/2&0
\end{pmatrix},
\qquad
Y_{\mathrm S}=
\begin{pmatrix}
-\sqrt{2}&0\\
0&0\\
0&0\\
\sqrt{2}&0
\end{pmatrix}.
\$
These configurations are unique up to orthogonal transformations. For the strain and SSTRESS losses
\$
\mathcal L_{\mathrm C}(Y):=\|YY^\top-B\|_{\mathrm F}^2,
\qquad
\mathcal L_{\mathrm S}(Y):=
\|D^{2}-D^{2}(Y)\|_{\mathrm F}^2,
\$
direct calculation gives 
$
\mathcal L_{\mathrm C}(Y_{\mathrm C})
=\frac94 < \frac{11}{4}
=\mathcal L_{\mathrm C}(Y_{\mathrm S}),
$ 
whereas 
$
\mathcal L_{\mathrm S}(Y_{\mathrm C})
= 18 > 12
=\mathcal L_{\mathrm S}(Y_{\mathrm S}).
$ 
Thus, each embedding is optimal under its corresponding criterion. CMDS produces a diamond-shaped configuration, whereas SSTRESS collapses objects $2$ and $3$ and produces a collinear configuration; see Figure~\ref{fig:cmds-sstress-example}.
\end{example}

\subsection{\rev{Related MDS Formulations}}

MDS can be formulated as optimization problems, where the objective functions, optimization variables and constraints vary across different scenarios. 

Let $\{p_{ij}\}$ be the observed nonnegative dissimilarities between $n$ objects. For a Euclidean configuration $Y=(y_1,\ldots,y_n)^\top\in\mathbb R^{n\times r}$, write $d_{ij}(Y)=\|y_i-y_j\|_2$. A squared-distance stress formulation estimates the transformation and configuration jointly:
\#\label{equ:MDS}
(\hat f,\hat Y)
\in \argmin_{{f\in\mathcal F,\,
            Y\in\mathbb R^{n\times r}}}
\sum_{i,j=1}^n w_{ij}
\left[f(p_{ij}^{2})-d_{ij}^{2}(Y)\right]^2.
\#
Here, $w_{ij}=w_{ji}\ge0$ are specified pairwise weights with $w_{ii}=0$, and $\mathcal F$ is a prescribed class of admissible transformations. The dissimilarities $p_{ij}$ are observed inputs, whereas $f$ and $Y$ are optimization variables. At the solution, $\hat f(p_{ij}^{2})$ and $d_{ij}^{2}(\hat Y)$ are the fitted transformed squared dissimilarities and squared distances, respectively. 

When $f$ is estimated jointly with $Y$, we may impose a normalization such as $\sum_{i,j}w_{ij}[f(p_{ij}^{2})]^2=c_0$ for a fixed $c_0>0$. This excludes the trivial solution $(f,Y)=(0,0)$, which yields zero loss for any data. 
When $f$ is fixed, $\mathcal F$ contains only that transformation and no additional normalization is imposed. With $w_{ij}=1$ for $i\ne j$ and $\mathcal F=\{\mathrm{id}\}$, where $\mathrm{id}(t)=t$, \eqref{equ:MDS} reduces to the SSTRESS criterion in \eqref{eq:opt_mds}. CMDS instead minimizes the strain criterion in \eqref{equ:CMDS-loss}, which fits the double-centered matrix rather than the squared dissimilarities directly.

MDS formulations can differ in their transformation of the observed proximities, pairwise weighting, treatment of measurement errors and outliers, and target geometry. Within the stress-based framework \eqref{equ:MDS}, metric MDS uses a fixed or parametrically specified transformation, whereas nonmetric MDS requires only that $f$ preserve the ordering of the observed proximities. Pairwise weights determine the contribution of each object pair to the loss. Probabilistic methods model how measurement errors arise, whereas robust methods limit the influence of outliers and gross errors through robust losses, weighting schemes, explicit contamination models,
or filtering procedures. Finally, the framework extends to non-Euclidean embeddings by changing the configuration space and the corresponding distance function. These choices can often be combined within a single MDS formulation.  

\subsubsection{Metric and Nonmetric MDS}

From an optimization perspective, an intriguing question is: 
\begin{quote}
{\it How does the CMDS solution $\tilde X_r$ behave when the observed distance or dissimilarity matrix $D$ is not a Euclidean distance matrix?}  
\end{quote}
\citet{sonthalia2021can} \rev{investigated this question by analyzing the squared-distance fitting error
\$
\| D^{2}({\tilde X_r})-D^{2}\|_{\rm F}^2, 
\$
where $D^{2}$ denotes the elementwise squared dissimilarity matrix and $D^{2}(\tilde X_r)$ contains the squared Euclidean distances between the embedded points. 
Their analysis shows that if $D$ is a Euclidean distance matrix, the error is nonincreasing as the embedding dimension $r$ increases. For non-Euclidean $D$, however, this error can increase with $r$, even as the strain loss decreases.}

\rev{
Stress-based MDS formulations directly fit dissimilarities and can be extended by introducing pairwise weights or restricting the transformation function to different classes, yielding the variants reviewed below.
}

\paragraph{Metric MDS.}  
In some applications, transforming \rev{the observed dissimilarities helps account for differences between their measurement scale and the distance scale of the embedding. In metric MDS, the transformation is fixed or restricted to a specified parametric family.}

A notable generalization is the linear MDS, where the transformation function $f$ is restricted to linear forms.  Typical examples include ratio MDS where $f(p_{ij})=b\cdot p_{ij}$ for some $b\geq 0$, and interval MDS where $f(p_{ij})=a+b\cdot p_{ij}$ for some $a,b\geq0$. In ratio MDS, the ratio between transformed dissimilarities equals the ratio between the original dissimilarities, i.e., $f(p_{ij})/f(p_{kl})=p_{ij}/p_{kl}$.  
This approach is useful when the scale of the data is irrelevant. For example, when constructing a European map from pairwise distances between countries, the absolute scale of distances is less important than the relative proportions. In interval MDS, the ratio of the differences between transformed dissimilarities matches the ratio of differences in the original data.  It is useful when only the differences between dissimilarities are meaningful, rather than their absolute values. 
   
When the transformation belongs to a parametric family of nonlinear functions, the resulting method is referred to as nonlinear metric MDS. In psychology, common nonlinear transformations include: logarithmic functions $f(p_{ij})=a+b\cdot \log(p_{ij})$, exponential functions $f(p_{ij})=a+b\cdot \exp(p_{ij})$, and quadratic polynomials $f(p_{ij})=a+b\cdot p_{ij}+c\cdot p_{ij}^2$. Selecting an appropriate model requires careful consideration of the specific assumptions underlying the application as well as the computational complexities each model introduces. 

\paragraph{Nonmetric MDS.}  
Nonmetric, or ordinal, MDS assumes that the observed dissimilarities are
reliable primarily through their ordering rather than their numerical
magnitudes. Let $P=(p_{ij})$ denote the observed dissimilarity matrix and let
$\Delta=(\delta_{ij})$ denote the fitted disparities. Define the order cone
\$
\mathcal C(P)
:= \left\{\Delta=(\delta_{ij}): p_{ij}\le p_{k\ell}\ \Longrightarrow\ \delta_{ij}\le\delta_{k\ell}\right\}.
\$
A generic nonmetric MDS formulation is
\#\label{eq:nonmetric-mds}
(\widehat\Delta,\widehat Y)\in \argmin_{{\Delta\in\mathcal C(P),\, 
Y\in\mathbb R^{n\times r}}}
\sum_{i<j}w_{ij}\left\{\delta_{ij}-d_{ij}(Y)\right\}^2,
\#
together with a normalization that fixes the otherwise unidentified scale. Equivalently, the fitted disparities may be written as $\delta_{ij}=f(p_{ij})$ for a nondecreasing transformation $f$.

This formulation replaces a single noisy numerical dissimilarity matrix by an admissible set of disparity matrices satisfying the trusted ordinal relations. 
Nonmetric MDS can therefore be viewed as a form of noise filtering: the fitted disparities can absorb magnitude perturbations that preserve the observed ordering, but not perturbations that alter it. Computationally, nonmetric MDS commonly alternates between updating the configuration $Y$ and estimating the order-constrained disparities by monotone or isotonic regression \citep{barlow1972isotonic,ramsay1988monotone,borg2005modern}.

A related approach reconstructs molecular configurations from incomplete and noisy distance information, such as that obtained from NMR measurements \citep{glunt1993molecular,trosset2000distance,grooms2009molecular}. 
For each pair $(i,j)$ with available distance measurements, uncertainty is represented by bounds
\$
\ell_{ij}\le \|y_i-y_j\|_2\le u_{ij}
\$
rather than an exact value. This is analogous to nonmetric MDS: both replace a single dissimilarity matrix by an admissible set, specified here by interval constraints and in nonmetric MDS by ordinal constraints. This use of distance bounds is distinct from psychometric interval MDS, in which an affine transformation of the measurement scale is fitted. 

\subsubsection{Weighted MDS}

The weight vector $\{w_{ij}\}$ in the loss function \eqref{equ:MDS} assigns varying importance to different proximities. By using different weight vectors, various weighted MDS methods can be derived, each suited for specific tasks. Weighted MDS plays a crucial role in nonlinear dimensionality reduction, with Sammon mapping \citep{sammon1969nonlinear} and curvilinear component analysis (CCA) \citep{demartines1997curvilinear} being prominent examples.  These methods aim to reduce dimensionality while preserving spatial distances. To better maintain the local structure of the data manifold, both approaches assign higher weights to smaller distances, ensuring that nearby points in the original space remain close in the low-dimensional embedding. 

\rev{
Specifically, Sammon mapping assigns weights inversely proportional to the observed dissimilarities, $w_{ij}=1/p_{ij}$, assuming $p_{ij}>0$ for $i<j$. Its loss is
\$
\mathcal L_{\mathrm{Sammon}}(Y)
= \frac{1}{\sum_{i<j}p_{ij}}\sum_{i<j}\frac{\left[p_{ij}-d_{ij}(Y)\right]^2}{p_{ij}},
\$
where $d_{ij}(Y)=\|y_i-y_j\|_2$. This loss can be minimized using diagonal Newton-type updates \citep{sammon1969nonlinear}. 
CCA instead uses weights that depend on distances in the embedding space:
\$
\mathcal L_{\mathrm{CCA}}(Y)
=\frac12\sum_{i\ne j}\left[p_{ij}-d_{ij}(Y)\right]^2
F_{\lambda}\!\left(d_{ij}(Y)\right).
\$
Here, $F_{\lambda}$ is a nonnegative, bounded, nonincreasing weighting function, and $\lambda$ controls the neighborhood scale. Thus, Sammon mapping emphasizes small observed dissimilarities, whereas CCA emphasizes small distances in the embedding. The boundedness of $F_{\lambda}$ prevents the weights from
diverging as embedded distances approach zero. An iterative algorithm for minimizing this criterion is described by \citet{demartines1997curvilinear}.
}

\subsubsection{Noise Models for MDS}\label{subsec:probMDS}

The CMDS criterion does not itself specify a probabilistic model for the observed dissimilarities. In many applications, however, pairwise dissimilarities are contaminated by measurement errors or are generated from latent random stimuli. Probabilistic MDS extends the classical framework by explicitly modeling the stochastic mechanism underlying the observed proximities, thereby enabling statistical inference on the latent configuration and uncertainty quantification.

Two major probabilistic formulations have been developed in the literature. The first is the \emph{hidden stimulus model}, where each observed object is regarded as a noisy realization of an underlying latent stimulus. Specifically, 
\$
x_i=\mu_i+\varepsilon_i,\qquad i=1,\ldots,n,
\$
where $\mu_i$ denotes the latent stimulus and $\varepsilon_i$ represents measurement noise. The objective is to estimate the latent configuration $M=(\mu_1,\ldots,\mu_n)^\top$ together with the corresponding Euclidean distance matrix.

The hidden stimulus model dates back to the pioneering work of \citet{thurstone1927law}, who introduced a one-dimensional Gaussian model. Subsequent extensions include the Hefner model \citep{hefner1958extensions} for multidimensional isotropic Gaussian stimuli and more general covariance structures developed by \citet{zinnes1983probabilistic} and \citet{mackay1989probabilistic}. Likelihood-based estimation is commonly adopted in these models. For example, \citet{zinnes1983probabilistic} considered Gaussian perturbations with heterogeneous variances and constructed the likelihood based on the noncentral chi-square distribution of pairwise distances. Since the resulting likelihood is analytically intractable, numerical optimization or approximate likelihood methods are typically employed.

An alternative formulation models the observed dissimilarities directly. Let
\$
d_{ij}^*=\|\mu_i-\mu_j\|
\$
be the true Euclidean distance between two latent stimuli. Representative dissimilarity models include 
\$
d_{ij}=d_{ij}^*+e_{ij},\quad {\rm or}\quad 
d_{ij}^2=(d_{ij}^*)^2+e_{ij},
\$
where $e_{ij}$ denotes measurement error. When repeated observations are available,
\$
d_{ijk}\sim
f(d_{ijk}\mid d_{ij}^*,\sigma^2),
\$
maximum likelihood estimation can be applied to estimate both the true dissimilarities and the noise level. Common choices include the log-normal model \citep{ramsay1977maximum} and heteroscedastic Gaussian models \citep{ramsay1982some}. Compared with hidden stimulus models, dissimilarity models are directly specified on the observed measurements and are therefore often easier to formulate statistically.

These models distinguish noise in latent stimuli from noise specified directly on observed dissimilarities. They provide the statistical setting for estimating latent configurations and distances, and motivate the analysis of noise effects and spectral corrections in Section~\ref{sec:CMDS_noise}.

\subsubsection{Robust MDS}\label{subsec:robustMDS}

Many standard MDS procedures rely on quadratic fitting criteria. CMDS minimizes strain in Gram-matrix space, whereas raw STRESS and SSTRESS minimize squared residuals on the distance and squared-distance scales, respectively. Grossly corrupted dissimilarities can therefore have substantial leverage and may distort the recovered configuration. For CMDS, a perturbation of a single squared dissimilarity generally changes many entries of the double-centered Gram matrix $B=-JD^{2}J/2$ \citep{cayton2006robust}. Such contamination may arise from instrument failures, recording errors, respondent fatigue, or deliberate manipulation. 

Representative robust MDS approaches fall into three broad groups.

\paragraph{Robust iterative updates.}  
Some methods modify the fitting criterion or its numerical updates to limit the contribution of large residuals. \citet{spence1989robust}, for example, proposed replacing mean-based gradient updates by median-based updates, thereby reducing the influence of extreme observations. The authors also suggested transforming observed dissimilarities into ranks before optimization to improve robustness. 

\paragraph{Robust objective functions.} 
Other approaches replace squared residuals by less outlier-sensitive criteria. Representative examples include least absolute residuals \citep{heiser1988multidimensional}, Huber- and Welsch-type losses, and correntropy-based criteria \citep{liu2007correntropy,he2013half,mandanas2016robust,mandanas2018m}. In the Euclidean-distance-matrix setting, \citet{cayton2006robust} proposed Robust Euclidean Embedding, which replaces the double-centered least-squares criterion of CMDS with a weighted entrywise $\ell_1$ fit to the observed squared dissimilarities, 
providing a robust alternative to CMDS.

\subparagraph{Explicit contamination models.} 
A related approach introduces explicit variables for contaminated dissimilarities. For example, \citet{forero2012sparsity} considered the model 
\$
p_{ij}=d_{ij}(Y^\star)+o_{ij}+e_{ij},
\$
where $Y^\star$ is the latent configuration, $o_{ij}$ is an additive gross error and $e_{ij}$ represents ordinary measurement noise. The configuration and outliers are estimated jointly through
\$
(\hat O,\hat Y) 
= \argmin_{O,Y}\left\{\sum_{i<j}(p_{ij}-d_{ij}(Y)-o_{ij})^2+\lambda\|O\|_1\right\},
\$
where the $\ell_1$ penalty promotes sparsity of the outlier matrix. Further developments include additional regularization and alternative robust loss functions
\citep{mandanas2016robust,mandanas2018m}.

\paragraph{Outlier detection and filtering.} 
Instead of modifying the optimization procedure, another line of research seeks to detect and remove suspicious dissimilarities before applying MDS. For example, \citet{blouvshtein2018outlier} observed that corrupted dissimilarities tend to violate the triangle inequality in many triples. Based on this geometric property, they proposed identifying outliers according to the number of broken triangles in which a dissimilarity participates.

Overall, robust MDS extends classical MDS by explicitly accounting for gross contamination in the input proximities. These methods substantially improve the stability of multidimensional scaling in practical applications where measurement errors or outliers are unavoidable. Robustness is therefore not tied to a particular MDS criterion: robust procedures can be developed for CMDS as well as metric or nonmetric stress-based formulations. 

\subsubsection{Non-Euclidean MDS}\label{sec:2.4}

Fundamentally, MDS is an embedding method that maps data into a new geometric space while preserving key characteristics of the original data. Although a Euclidean space is often preferred for its simplicity and interpretability, there are cases where embedding into a non-Euclidean space better aligns with the specific requirements of the task. Below, we discuss several non-Euclidean examples and detail their respective applicability. 

\paragraph{$L_p$ space embedding.} 
The $L_p$ space is $\RR^m$ endowed with the $L_p$ norm, $\norm{x}_p=(\sum_a|x_a|^p)^{1/p}$, which generalizes the Euclidean space $\RR^m$ when $p=2$. For $p=1$, the $L_1$ distance is known as the city-block metric, as it sums the absolute differences across coordinates similarly to computing distances on a city grid. In general, $L_p$ space offers a new way of modeling data by altering how elements across $m$ coordinates are aggregated. This flexibility can be incorporated into MDS methods by using the $L_p$ distance as the dissimilarity measure: 
\$
d(x_i,x_j)=\norm{x_i-x_j}_p=\left(\sum_{a=1}^m|x_{ia}-x_{ja}|^p\right)^{1/p}. 
\$ 
One can solve the $L_p$ MDS problem using gradient-based methods. In practice, the cases $p=1$ and $2$ are the most commonly used $L_p$ MDS methods, as their corresponding distances are more interpretable than those derived from other values of $p$. Embedding data in a $2D$ plane is also a common approach, allowing for meaningful conclusions to be drawn by visually examining the distances between distinct objects in the $2D$ plane. However, when $p\neq 2$, caution is warranted in interpreting the results. The distances in the $L_p$ MDS space may not align with conventional perceptions, potentially leading to misleading interpretations of the data structure. Thus, it is essential to consider the implications of the chosen $p$ value on the overall analysis and conclusions drawn from the embedded space.  

\paragraph{Spherical and hyperbolic embeddings.}  
Another generalization of Euclidean spaces includes spherical and hyperbolic spaces, both of which are manifolds of constant curvature. One rationale for utilizing these spaces is that a curved manifold cannot be embedded into a Euclidean space isometrically. As a result, embedding data into a curved space can be more favorable. Spherical and hyperbolic embeddings of data are particularly relevant in practice \citep{wilson2014spherical}. 
For example, data on the surface of the Earth naturally lie on a sphere, while complex networks often exhibit hyperbolic geometry \citep{krioukov2010hyperbolic}. 
Thus, embedding such data in spherical or hyperbolic spaces is suitable. Implementation of spherical and hyperbolic MDS is analogous to $L_p$ embedding, wherein the target distance is replaced with the geodesic distance on the corresponding manifold. To compute the MDS configuration, one can employ Riemannian optimization techniques. \cite{wilson2014spherical} provide comprehensive details on spherical and hyperbolic embeddings and demonstrate their effectiveness across several real data applications.

\section{Classical Multidimensional Scaling under Noise}\label{sec:CMDS_noise}

The historical development of CMDS reveals that its practical relevance has always been tied to the challenge of handling imperfect data. From the earliest formulations, researchers recognized that while CMDS was mathematically elegant in the noise-free case, real-world proximities are inevitably contaminated by measurement error or may not be strictly Euclidean. 

Torgerson's methodology included an additive-constant problem. In his approach, the estimated comparative distances had an undetermined zero point. A common constant therefore had to be estimated and added to the off-diagonal comparative distances to obtain absolute distances. For errorless data, Torgerson sought a constant yielding a Euclidean representation of the lowest possible dimension \citep{torgerson1952multidimensional}. 

Torgerson also replaced reference-point centering with equal-weight centering, placing the unweighted centroid of the configuration at the origin. This gives the familiar double-centering formula $B=-JD^2J/2$, where $D^2$ denotes elementwise squared distances. Centering fixes the coordinate origin, but it does not ensure that $B$ is positive semidefinite when the distances contain errors. 

For noisy data, Torgerson sought a spectrum with a few large positive eigenvalues representing meaningful dimensions and smaller eigenvalues around zero representing error. Estimating the additive constant does not guarantee this separation. Modern CMDS constructs an approximate embedding from a given dissimilarity matrix by retaining selected positive eigenvalues and their eigenvectors of $B$. The extent to which this embedding preserves the underlying structure depends on the noise, motivating the analyses reviewed in this section.

\rev{This section reviews the statistical behavior of CMDS under signal-plus-noise models. We first examine how noise affects embedding accuracy and downstream clustering, and then discuss high-dimensional debiasing methods for mitigating these effects.}

\subsection{The noise effect on CMDS embedding}\label{subsec:noise effect}

We consider the noise effect under a {\it hidden stimulus model}. Specifically, the observed dissimilarities are modeled as $p_{ij}=d(x_i,x_j)=\norm{x_i-x_j}$ with $\{x_i\}$ generated from a signal-plus-noise model: 
\#\label{signal-noise model}
x_i=\mu_i+\varepsilon_i\in \RR^d,\ 1\le i\le n, 
\#
where $\{x_i\}$ are independent but unobserved, and the noise $\varepsilon_i$ are identically and independently Gaussian distributed with mean zero and variance $\var (\varepsilon_i)=\sigma^2 I_d$ \footnote{For simplicity, we assume Gaussian noise. This assumption can be relaxed to a sub-Gaussian assumption for finite-sample analysis \citep{little2023analysis} and a sufficient bounded moment assumption for asymptotic analysis \citep{peterfreund2021multidimensional}.}.  Let $M=(\mu_1, \ldots, \mu_n)^\top\in \RR^{n\times d}$ represent the unobserved configuration of the noiseless stimuli and $X=(x_1, \cdots, x_n)^\top\in \RR^{n\times d}$.  

\paragraph{An intuitive understanding.}  

We start with the noiseless case where $\sigma^2=0$. This baseline allows us to establish a clear reference point for evaluating how noise affects the embedding quality of CMDS. The CMDS embedding uses the top  $r$  eigenvalues and their corresponding eigenvectors of $-JD^2(M)J/2$, where $D^2(M)=[d^2(\mu_i,\mu_j)]$ is the unobserved and noiseless distance matrix constructed from $\{\mu_i\}$, to construct a low-dimensional configuration that projects the  $d$-dimensional stimuli  $\mu_i$  into a lower  $r$-dimensional space. This embedding is noiseless and is considered the ground truth. 
In practice, however, we can only observe a noisy version of $D^2(X)$, and thus the resulting CMDS embedding will deviate from this ideal. 

Consider the noise effect under the {hidden stimulus model} specified above. Ideally,  we want to perform CMDS on the distance matrix $D^2(M)$, but we only have the noisy data $X$ and the noisy distance $D^2(X)$ available. The quality of the resulting embedding $\hat{V}_r\hat{\Lambda}_r^{1/2}$, as defined in \eqref{embedding_quality_anna}, depends on the leading eigenvalues and eigenvectors of $\bar{X} \bar{X}^\top$. Without considering the effect of double centering in $\bar X\bar X^\top$, we have 
\$
\lambda_i(\mathbb{E}( X X^\top))=\lambda_i( M M^\top +\sigma^2 d I_n).
\$ 
This indicates that the eigenvalues of $MM^\top$ are consistently overestimated by the order of $\sigma^2 d$ when using the sample eigenvalues $\{\hat\lambda_i\}_{i=1}^n$ of the Gram matrix $XX^\top$. 
As the dimensionality $d$ or the noise variance $\sigma^2$ increases, the accumulated noise introduces greater biases in the sample eigenvalues. This phenomenon aligns with the well-known Baik-Ben Arous-P\'ech\'e (BBP) phase transition observed in sample covariance matrices within the random matrix theory literature (see e.g. \cite{baik2005phase,baik2006eigenvalues}). Moreover, the leading eigenvectors of 
$X X^\top$ are not consistent estimators for those of $MM^\top$ in high-dimensional regimes (see e.g. \cite{lu2002sparse}, 
\cite{johnstone2009sparse} and \cite{paul2007asymptotics}). 
This degradation damages the performance of CMDS and downstream applications, particularly in high-dimensional settings. 

\paragraph{The embedding quality.}   

\cite{little2023analysis} further establish a theoretical framework for analyzing the quality of the CMDS embedding \eqref{equ:CMDS-loss} and for investigating  CMDS-based clustering from a finite-sample perspective. Recall that double centering, as defined in \eqref{double_centering}, relates the distance matrix \( D^2(X) \) to the Gram matrix \( \bar{X}\bar{X}^\top \). Assume the noiseless Gram matrix $\bar M \bar M^\top = (JM)(JM)^\top$,  formed by the centered signals $\bar M=(\mu_1, \ldots, \mu_n)^\top - \mathbf 1_n\bar\mu^\top\in \RR^{n\times d}$, is approximately low rank with rank $r$.  

To evaluate the quality of the CMDS solution, \citet{little2023analysis} propose using the difference between the empirical CMDS embedding and its population counterpart. Specifically, up to a rotation matrix $R$, the embedding quality is defined as: 
\#\label{embedding_quality_anna}
{\rm Embedding\ Quality}:=\|V_r \Lambda_r^{1/2}-\hat V_r \hat \Lambda_r^{1/2}\|_{\max},
\#
where $r$ denotes the embedding dimension, and $\Lambda_r = {\diag}(\lambda_1,\cdots,\lambda_r)\in \RR^{r\times r}$ (resp. $\hat \Lambda_r = {\rm diag}(\hat \lambda_1,\cdots,\hat\lambda_r)$) contains the top-$r$ eigenvalues $\{\lambda_i\}_{1\le i\le r}$ (resp. $\{\hat \lambda_i\}_{1\le i\le r}$) of $\bar M \bar M^\top$ (resp. $\bar X\bar X^\top$), and $V_r = (v_1,\cdots,v_r)\in \RR^{n\times r}$ (resp. $\hat V_r = (\hat v_1,\cdots,\hat v_r)$) contains the corresponding eigenvectors of $\bar M \bar M^\top$ (resp. $\bar X\bar X^\top$). 
An informal statement of the main result \citep[Theorem~2.3]{little2023analysis} is: 
\$
\|V_r \Lambda_r^{1/2}-\hat V_r \hat \Lambda_r^{1/2}R\|_{\max} 
\lesssim {\rm Bound}\left(\sigma,\zeta,\rho,\frac{d}{n}\right)
\$
for some rotation matrix $R$. Here, $\zeta=n \max_{\lambda_i>0}\|v_i\|_\infty^2$ is the incoherence parameter measuring eigenvector delocalization, and $\rho={\lambda_1}/{\lambda_r}$. This result indicates that the quality of the CMDS embedding depends on the noise level, specifically the variance $\sigma^2$, the behavior of the eigenvectors and eigenvalues of the matrix $\bar M \bar M^\top$, and the aspect ratio $d/n$. When the dimension $d$ is much larger than the sample size $n$\footnote{The specific condition is: $d\gtrsim n^2$ and $\zeta \lesssim (d/n)^{1/3}$}, the leading term is
\$
\|V_r \Lambda_r^{1/2}-\hat V_r \hat \Lambda_r^{1/2}R\|_{\max} \lesssim \sigma \zeta^{3/2}\sqrt{\frac{d}{n}}. 
\$
Notably, the performance of CMDS deteriorates rapidly as the dimensionality $d$ or the variance proxy grows. 

\rev{
Following \citet{peterfreund2021multidimensional}, we evaluate how accurately an embedding recovers the noiseless configuration $M$. For an embedding $\tilde X_r\in\mathbb R^{n\times r}$ with $r\le d$, we denote the squared alignment loss by 
\#\label{embedding loss}
M_n(M,\tilde X_r)
:=
\min_{{R\in\mathbb R^{d\times d},\, R^\top R=I_d}}
\left\|
JM-J\bigl[\tilde X_r,\mathbf 0_{n\times(d-r)}\bigr]R
\right\|_{\mathrm F}^2.
\#
Here, centering removes differences due to the choice of coordinate origin, and the orthogonal matrix $R$ accounts for rotations and reflections, and the zero block places the embedding in the same ambient space as $M$. In the noiseless case, the CMDS embedding has zero loss whenever $r\ge r_0:=\operatorname{rank}(JM)$, where $r_0$ is the affine dimension of the noiseless configuration.}

\rev{
Under the fixed-rank signal-plus-noise asymptotic model of \citet{peterfreund2021multidimensional}, suppose that $d/n\to\gamma\in(0,\infty)$ and
$\lambda_j(\bar M\bar M^\top)/n\to\theta_j$. A BBP-type spectral phase transition occurs at
\$
\theta_j=\sigma^2\sqrt{\gamma}.
\$
Equivalently, the transition threshold for the unnormalized signal Gram matrix $\bar M\bar M^\top$ is asymptotically $\sigma^2\sqrt{nd}$. When $\theta_j\le\sigma^2\sqrt{\gamma}$, the $j$-th empirical eigenvector of $\bar X\bar X^\top$ is asymptotically orthogonal to the corresponding eigenvector of the noiseless Gram matrix $\bar M\bar M^\top$ and therefore does not consistently estimate it. Above the threshold, their limiting absolute inner product is generally less than one, whereas consistency up to sign requires this inner product to converge to one. The limiting loss analysis also shows how increasing noise degrades CMDS reconstruction in high-dimensional settings. This is qualitatively consistent with the finite-sample results of \citet{little2023analysis}, although the two studies use different measures of embedding error.
}

\subsection{\rev{Clustering based on CMDS Embeddings}}\label{subsec:downstream_cluster}

\rev{Having examined how noise affects the CMDS embedding itself, we next consider how this degradation propagates to downstream tasks, focusing on clustering as an important example. In particular, the curse of dimensionality also affects clustering performance based on the CMDS embedding $\{\tilde x_i\}$.} 
Suppose $\{x_i\}_{1\le i\le n}$ are independently generated from a $K$-mixture Gaussian distribution $\sum_{k=1}^K \alpha_k\cN (\mu_k, \Sigma)$\footnote{We assume a Gaussian mixture for simplicity, and this assumption can be relaxed, for example, to a sub-Gaussian mixture \citep{little2023analysis}.}. Specifically, let $\mathbf \alpha=\{\alpha_k>0: k\in [K]\}$ be a probability mass function and $\{\cN (\mu_k,\Sigma): k\in [K]\}$ be $K$ Gaussian distributions on $\RR^d$, where $[K]:=\{1,\cdots, K\}$. Moreover, let $\ell_i$ denote the membership of the $i$-th sample, that is, $\ell_i=k$ if and only if $x_i\sim \cN (\mu_k,\Sigma)$. This corresponds to the signal-plus-noise model \eqref{signal-noise model} with $\varepsilon_i\overset{i.i.d.}{\sim}\cN (0,\Sigma)$:
\$
x_i= \mu_{\ell_i}+\varepsilon_i,\  1\le i\le n.
\$

\rev{
For the estimated cluster labels $\hat\ell=(\hat\ell_1,\ldots,\hat\ell_n)$, define the misclustering rate as 
\$
{\rm MissRate}(\ell,\hat\ell)
:=
\min_{\pi\in\cO_K}
\frac{1}{n}\sum_{i=1}^n
\mathbb{I}\{\pi(\hat\ell_i)\neq\ell_i\},
\$
where $\cO_K$ is the set of permutations of $[K]$ and $\ell=(\ell_1,\ldots,\ell_n)$ is the true label vector. The minimization accounts for the arbitrary numbering of clusters. We say that $\hat\ell$ is weakly consistent if ${\rm MissRate}(\ell,\hat\ell)=o_p(1)$, 
and achieves exact recovery if $\Pr\bigl\{{\rm MissRate}(\ell,\hat\ell)=0\bigr\}\rightarrow 1$ as $n\to\infty$. 
}

\citet{little2023analysis} demonstrate that ensuring \footnote{The embedding $\{\tilde x_i\}$ is called a perfect geometric representation of the labels $\ell$ if  \eqref{perfect_representation} holds.} 
\rev{
\#\label{perfect_representation}
\begin{aligned}
d_{\rm btw}(\{\tilde x_i\},\ell)
:=\min_{{i,j:\, \ell_i\neq\ell_j}}
\|\tilde x_i-\tilde x_j\|_2 
>2\max_{{i,j:\, \ell_i=\ell_j}}
\|\tilde x_i-\tilde x_j\|_2
=:2d_{\rm in}(\{\tilde x_i\},\ell)
\end{aligned}
\#
with high probability is sufficient for exact recovery by hierarchical clustering with single, complete, or average linkage, with the number of clusters set to $K$. For Lloyd's $k$-means algorithm, an appropriate initialization is additionally required.
}

The in-class distance $d_{\rm in}(\{\tilde x_i\},\ell)$ depends on the noise level $\sigma^2$ of $\{\varepsilon_i\}$, while the between-class distance $d_{\rm btw}(\{\tilde x_i\},\ell)$ is primarily determined by $\mu_{\rm diff}:=\min_{i\neq j}\|\mu_i-\mu_j\|_2$, which measures the separation between classes $\{\mu_i\}_{1\le i\le K}$. 
\cite{little2023analysis} show that the CMDS embedding satisfies the condition \eqref{perfect_representation} when 
\$
\mu_{\rm diff} \gtrsim \frac{\| \bar{X} \bar{X}^\top - \bar{M} \bar{M}^\top \|_2}{(\lambda_r n)^{1/2}} + \frac{\| \bar{X} \bar{X}^\top - \bar{M} \bar{M}^\top \|_2^{1/2}}{n^{1/2}} + \frac{\| \bar{X} \bar{X}^\top - \bar{M} \bar{M}^\top \|_\infty}{(\lambda_r n)^{1/2}},
\$
which depends on the leading term $\|\bar{X} \bar{X}^\top - \bar{M} \bar{M}^\top\|_\infty / (\lambda_r n)^{1/2}$. Furthermore, \citet{little2023analysis} provide a high-probability bound for $\|\bar{X} \bar{X}^\top - \bar{M} \bar{M}^\top\|_\infty$ as 
\#\label{infinity_bound_anna}
\|\bar{X} \bar{X}^\top - \bar{M} \bar{M}^\top\|_\infty
\lesssim \| E E^\top - \text{diag}(E E^\top)\|_\infty 
\le n \|E E^\top - \text{diag}(E E^\top)\|_{\max} 
\le \sigma^2 \sqrt{d} n \log n,
\#
where $E=(\varepsilon_1,\cdots,\varepsilon_n)^\top\in \RR^{n\times d}$ denotes the noise matrix. Taking the ratio of $\mu_{\rm diff}^2$ and $\sigma^2$ as the signal-to-noise ratio, aka ${\rm SNR}:=\mu_{\rm diff}^2/\sigma^2$, \eqref{infinity_bound_anna} leads to Theorem~3.2 in \citet{little2023analysis}, which states that the CMDS embedding $\hat V_r \hat \Lambda_r^{1/2}$ achieves exact recovery when 
\#\label{exact_recovery_condition}
{\rm SNR}\gtrsim d^{1/2}\log n +\frac{d}{n}. 
\#

The upper bound in \eqref{infinity_bound_anna}, and consequently the SNR condition in \eqref{exact_recovery_condition}, can be further sharpened by taking into account the independence structure of the entries in $EE^\top - {\rm diag}(EE^\top)$. In fact, \cite[Theorem~5.4]{patel2023consistency} relaxes the SNR requirement as 
\$
{\rm SNR}\gtrsim \left( \frac{d \log n}{n}\right)^{2/3}+\sqrt{\frac{d+\log n}{n}} \log n +\log n, 
\$
where the authors additionally assume
\$
{\rm SNR}\cdot {\rm min}\left\{\frac{n}{d}, \frac{\sqrt{n}}{\sqrt{\log n (d+\log n)}},1 \right\}\rightarrow \infty. 
\$

These SNR conditions for exact recovery highlight the effect of the noise level $\sigma^2$ and the aspect ratio $d/n$ on clustering performance. They also suggest that the performance of  CMDS-based clustering deteriorates significantly in high-dimensional settings when the SNR is low. Moreover, \citet{little2023analysis} identify SNR conditions for exact recovery of labels under three dimensional regimes: ${\rm SNR}\gtrsim \log n$ for low dimensions where $d\lesssim 1$; ${\rm SNR}\gtrsim d^{1/2}\log n$ for moderate dimensions where $1 \ll d\lesssim (n \log n)^2 $; and ${\rm SNR}\gtrsim d/n$ for high dimensions where $d\gtrsim (n \log n)^2$.  
\rev{
These results motivate the development of debiasing that reduces the impact of noise on CMDS in high-dimensional settings, which we discuss next.
}

\subsection{\rev{Mitigating the noise effect}}\label{subsec:CMDS_high}

\rev{
In high-dimensional MDS, the number of objects $n$ is comparable to the ambient dimension $d$  of the space in which the original attribute vectors $x_i$ reside.
The results reviewed in Sections~\ref{subsec:noise effect} and \ref{subsec:downstream_cluster} show that noise can substantially degrade both the CMDS embedding and its downstream clustering performance, particularly in high-dimensional settings. 
We therefore now turn to methods for mitigating these adverse effects of noise.
Since CMDS is constructed from the leading eigenvalues and eigenvectors of the doubly centered distance matrix, a natural way to mitigate these effects is to understand and correct how noise perturbs this eigenstructure. This eigenstructure perspective is closely related to matrix perturbation phenomena studied in high-dimensional principal component analysis. As highlighted by \citet{fan2018principal}, the eigenvalues and eigenvectors obtained from a noiseless matrix can significantly differ from those derived from a noisy data matrix.} 
This discrepancy can introduce considerable bias and result in a loss of information. Consequently, the quality of the MDS embedding critically depends on the dimensionality and the noise level present in the data, as summarized in Section~\ref{subsec:noise effect}.  

\rev{
To address spectral bias in high dimensions, \citet{little2023analysis} consider the oracle correction $\hat\lambda_i\mapsto \hat\lambda_i-\operatorname{tr}(\Sigma)$ for the leading eigenvalues of the unnormalized centered Gram matrix $\bar X\bar X^\top$. 
\citet{peterfreund2021multidimensional} propose MDS+, which applies nonlinear shrinkage to normalized singular values of $\bar X/\sqrt d$. Let $\hat\lambda_i$ and $\hat v_i$ be the eigenvalues and corresponding eigenvectors of $B=\bar X\bar X^\top$, where $\bar X=JX$. Under their white-noise model, with noise entry variance $\sigma^2$ in our notation, the optimal shrinker $\eta^\dagger$ is applied to $\sqrt{\hat\lambda_i/d}$, the singular values of $\bar X/\sqrt d$. This shrinker depends on the noise level and the aspect ratio
of the data matrix. Define the adjusted Gram eigenvalues by 
\$
\lambda_i^\dagger
:=d\left[\eta^\dagger\left(\sqrt{\hat\lambda_i/d}\right)\right]^2,
\qquad
\Lambda_r^\dagger
:=\operatorname{diag}(\lambda_1^\dagger,\ldots,\lambda_r^\dagger).
\$
The MDS+ embedding on the original data scale is
\begin{align}\label{MMDS_embeding}
X_r(\eta^\dagger)
:=\hat V_r(\Lambda_r^\dagger)^{1/2},
\end{align}
where $\hat V_r=(\hat v_1,\ldots,\hat v_r)$ and
$r$ is the number of nonzero shrunken singular values. This approach is related to the broader literature on optimal spectral shrinkage for matrix denoising and covariance estimation \citep{gavish2017optimal,donoho2018optimal}. 
}

\rev{
A related problem is selecting the embedding dimension for CMDS through singular-value hard thresholding.} \citet{peterfreund2021multidimensional} demonstrate that the CMDS embedding with dimension $r$ achieves the same loss as the Singular Value Hard Threshold estimator \citep{gavish2014optimal} for a specific threshold $\lambda$, as measured by $M_n$. Consequently, determining an optimal embedding dimension $\hat r$ translates to identifying the optimal hard threshold $\lambda^*$ that minimizes the loss. 
Notably, this choice $\hat r$ also depends on both the noise level $\sigma$ and the aspect ratio $d/n$, underscoring the impact of noise on MDS performance, particularly in high dimensions. The {\tt Python} and {\tt Matlab} code for calculating the optimal hard threshold $\lambda^*$ is publicly available \citep{peterfreund2018code}, facilitating the straightforward computation of the optimal embedding dimension $\hat r$. 

\rev{
For clustering, \cite{little2023analysis} show that the debiasing $\hat\lambda_i\mapsto
\hat\lambda_i-\operatorname{tr}(\Sigma)$ can improve label recovery under their high-dimensional assumptions.}
More specifically, the debiased CMDS embedding $\tilde V_r \hat \Lambda_r^{1/2}$ exactly recovers the labels whenever ${\rm SNR}\gtrsim n+d^{1/2}$, which relaxes the condition \eqref{exact_recovery_condition} in the high-dimensional regime where $d\gtrsim n^2$.    

\rev{
\citet{peterfreund2021multidimensional} show that the shrinker $\eta^\dagger$ minimizes the limiting loss associated with \eqref{embedding loss} among continuous shrinkage functions, under their high-dimensional asymptotic model and normalization. The resulting MDS+ embedding has limiting loss no greater than that of CMDS, even when the CMDS embedding dimension is optimally selected. These comparisons evaluate recovery of the noiseless configuration $M$ and concern asymptotic losses, and they do not imply that MDS+ has smaller loss for every finite sample.}

\rev{
The methods reviewed in this subsection address the spectral distortion caused by noise in CMDS. Eigenvalue debiasing aims to improve estimation of the centered signal configuration, while dimension selection determines which components are retained. Their performance depends on the noise model, signal strength, and dimensional regime, so improved embedding accuracy should not be interpreted as a general guarantee of exact recovery. When only pairwise distances are observed, the configuration is identifiable only up to translation and orthogonal transformations; its pairwise distances are unchanged by these transformations. 
}

\section{Discussion} \label{sec:conclusion}

In this article, we have reviewed multidimensional scaling methods for handling noisy data. Specifically, we examined CMDS under signal-plus-noise models for the observed distances and stimuli and analyzed the impact of noise levels on CMDS embeddings. Additionally, we treated outliers as noise, assessing their effects on MDS and exploring various robust strategies to mitigate outlier interference. We conclude with several potential research directions. 
First, MDS optimization problems are generally non-convex, making it challenging to design algorithms with provable convergence to the global optimum. Exploring algorithm-specific convergence theories remains valuable for developing more effective methods.  
Second, CMDS struggles under low signal-to-noise ratios in high-dimensional settings. Future work could investigate whether structural assumptions, such as sparsity, might enhance MDS performance in such cases. 
Third, with the increasing focus on data privacy, it would be insightful to study how privacy-preserving mechanisms influence MDS outcomes and then integrate privacy constraints into MDS frameworks. 
Other promising directions include developing MDS for noisy data on manifolds or with specific geometric structures, as well as decentralized and time-varying MDS.

\bibliographystyle{apalike}
\bibliography{references}

\end{document}